\documentclass[preprint,aps,amsmath,amssymb,amsfonts,showkeys]{revtex4-2}
\usepackage{graphicx,xcolor}
\usepackage{dcolumn}
\usepackage{bm}
\usepackage{times}
\usepackage{multirow}
\usepackage{color}

\usepackage{ulem}

\usepackage[
    bookmarks=true,
    bookmarksnumbered=true,
    colorlinks=true,
    linkcolor=black,
    citecolor=blue,
    filecolor=black,
    urlcolor=blue
]{hyperref}

\begin{document}

\title{Phonon drag and ambipolar enhancement of the Nernst effect in high-mobility semimetal WSi$_2$}

\author{Shoya~Ohsumi$^1$}
\email{6226702@ed.tus.ac.jp}
\author{Yoshiki~J.~Sato$^{2}$}
\author{Shogo~Yoshida$^1$}
\author{Ryuji~Okazaki$^1$}

\affiliation{$^1$Department of Physics and Astronomy, Tokyo University of Science, Noda 278-8510, Japan}
\affiliation{$^2$Graduate School of Science and Engineering, Saitama University, Saitama 338-8570, Japan}

\begin{abstract}
The Nernst effect has been widely studied as a probe of electronic structures and scattering mechanisms. Here, we report the Nernst effect in the topologically trivial compensated semimetal WSi$_{2}$. The Nernst thermopower reaches $695\,\mathrm{\mu V/K}$ at 25 K and 6 T, comparable to those reported for topologically nontrivial semimetals.
We estimate the Nernst thermopower into the single-band contribution and ambipolar contributions arising from thermal diffusion and phonon-drag effect. We find that the phonon-drag contribution and high carrier mobility play a dominant role in the large Nernst response.
We further establish a scaling relation that incorporates the ambipolar contribution from thermal diffusion and find that the Nernst thermopower in multicarrier systems can be enhanced by the ambipolar conduction. Our results provide a framework for understanding the large Nernst effect in multicarrier systems, particularly in semimetals.

\end{abstract}
\maketitle

\section{introduction}
\begin{figure}[t]
\begin{center}
\includegraphics[width=7.cm]{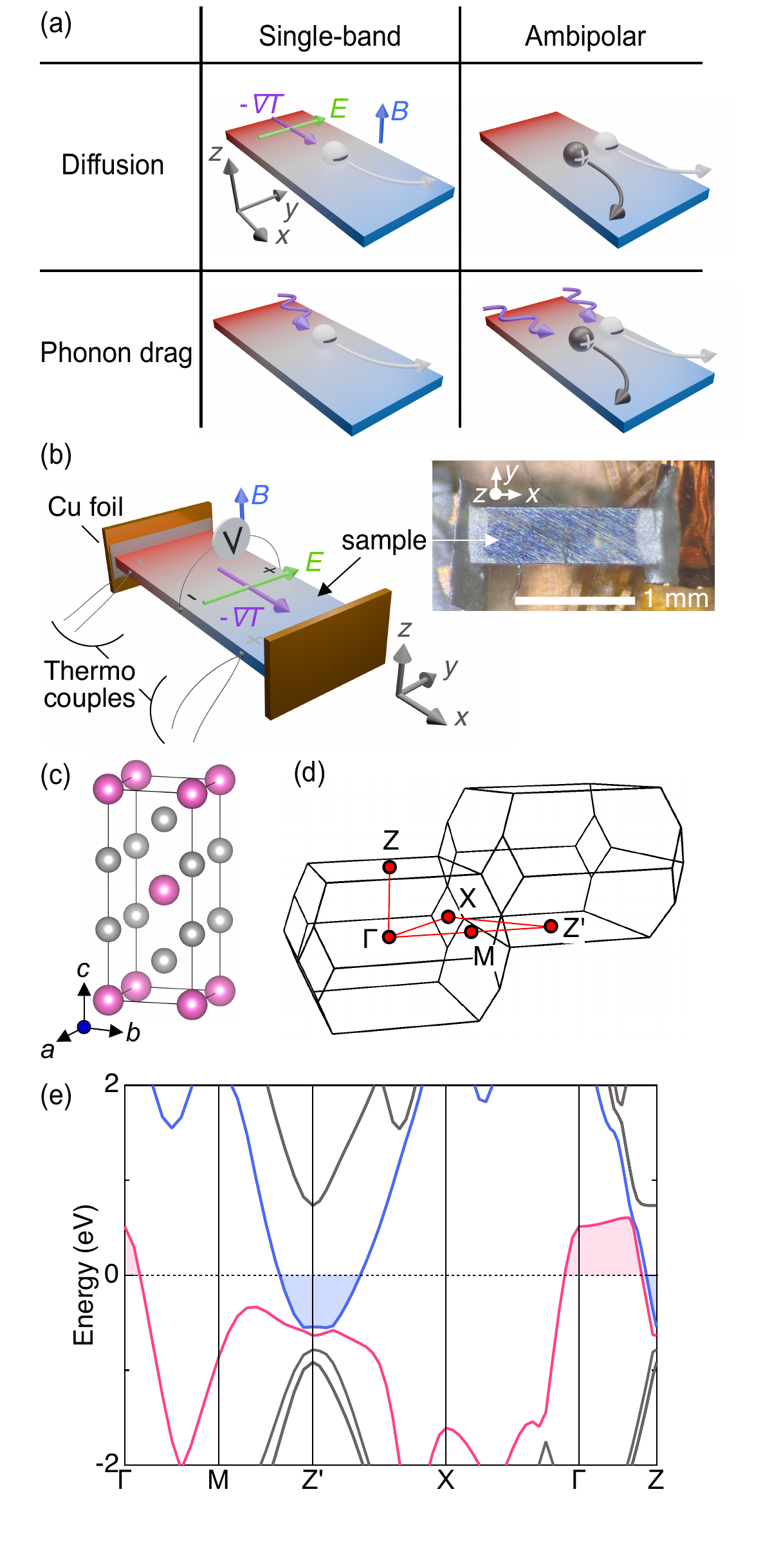}
\caption{
(a) Schematic illustration of the various components of Nernst thermopower. An electric field $\bm{E}$ is induced along the $y$ direction by a temperature gradient $\bm{\nabla}T$ and a magnetic field $\bm{B}$ applied along the $x$ and $z$ directions, respectively. The upper left, upper right, lower left, and lower right panels illustrate the single-band diffusive, ambipolar diffusive, single-band phonon-drag, and ambipolar phonon-drag contributions, respectively.
(b) Experimental setup for the Nernst measurements. The $+$ and $-$ signs indicate the voltage terminals connected to the voltmeter. The inset in the upper right shows a photograph of the actual experimental setup.
(c) Crystal structure of WSi$_{2}$, visualized using VESTA \cite{Momma2011}. The pink and gray spheres represent W and Si atoms, respectively.
(d) Brillouin zone of WSi$_{2}$. High-symmetry points are also shown.
(e) Band structure of WSi$_{2}$. The pink and blue lines indicate the hole and electron bands, respectively.
}
\label{fig1.concept}
\end{center}
\end{figure}

Nernst effect, in which a thermoelectric voltage develops perpendicular to both the temperature gradient and the magnetic field, was the first transverse thermoelectric (TTE) effect discovered in elemental bismuth in 1886 \cite{v1886ueber}. Since then, the Nernst effect has been widely studied both theoretically and experimentally in superconducting materials \cite{huebener1969nernst,xu2000vortex,ussishkin2002gaussian,pourret2006observation}, organic compounds \cite{wu2005giant,konoike2013anomalous}, and semimetals \cite{fu2018large,watzman2018dirac,xu2021,li2022,Pan2022WTe2}. The Nernst effect is experimentally characterized by the Nernst thermopower, $S_{yx}=E_{y}/\nabla_{x}T$, where $\nabla_{x}T$ and $E_{y}$ are the temperature gradient along the $x$ direction and the resulting electric field along the perpendicular $y$ direction, under magnetic field $B$ applied along the $z$ direction, as shown in Fig. \ref{fig1.concept}(a). In particular, semimetallic compounds can exhibit a large Nernst effect \cite{behnia2007,fu2018large,fu2020,Pan2022WTe2,nakano2024,laha2025nernst,pavlosiuk2026coexistence}, and the colossal Nernst responses have attracted considerable interest as promising TTE materials \cite{harman1964oriented,Uchida2022,wu2024large,pan2024topological,adachi2025fundamentals}.

As schematically shown in Fig. \ref{fig1.concept}(a), the Nernst thermopower can be classified from two complementary perspectives: the mechanism driving the charge-carrier flow and the number of carrier types involved. From the former perspective, the Nernst thermopower consists of thermal-diffusion and phonon-drag contributions. The thermal-diffusion contribution originates from the diffusion of charge carriers driven by a temperature gradient and their deflection by the Lorentz force, and is related to the energy dependence of the carrier scattering \cite{sondheimer1948theory,delves1965,behnia2009}. In contrast, the phonon-drag contribution originates from a nonequilibrium phonon distribution. Under a temperature gradient, phonons drift from the hot side toward the cold side and transfer energy and momentum to charge carriers, thereby generating an additional thermoelectric voltage \cite{delves1965,masuki2021origin}.

From the perspective of the number of carrier types, these contributions can be further classified into single-carrier and ambipolar contributions. In a single-carrier system, the thermal-diffusion contribution corresponds to the conventional diffusive Nernst effect. Sondheimer pointed out that the diffusive Nernst effect can be negligibly small in a single-band metal with an energy-independent scattering time, a phenomenon now known as the Sondheimer cancellation \cite{sondheimer1948theory}. Subsequently, Behnia and co-workers established a scaling relation for the single-band diffusive Nernst thermopower in terms of the carrier mobility and Fermi energy as
\begin{align}
S_{yx}
&=-\dfrac{\pi^2}{3}\dfrac{k_{\mathrm{B}}}{e}
\mu B\dfrac{k_{\mathrm{B}}T}{E_{\mathrm{F}}},
\label{eq:intro_Syx_intrinsic}
\end{align}
where $T$ is the absolute temperature; $e$ and $k_{\mathrm{B}}$ are the elementary charge and the Boltzmann constant; and $\mu$ and $E_{\mathrm{F}}$ are the carrier mobility and the Fermi level \cite{bel2004thermoelectricity,behnia2007,behnia2009,behnia2016nernst}. In multicarrier systems, an additional ambipolar contribution arises from the simultaneous transport of electrons and holes \cite{delves1965,bel2003ambipolar,cohn2012}. Electrons and holes thermally diffuse from the hot side toward the cold side, and the resulting ambipolar electric current is deflected by the Lorentz force, producing a transverse electric response \cite{fu2018large,chen2021,Pan2022WTe2}. The ambipolar contribution can also arise from phonon drag \cite{xu2021,li2022}.

Despite extensive studies of the Nernst effect, the simultaneous quantitative separation of these contributions remains insufficiently explored. Previous analyses of experimental data have distinguished diffusive and phonon-drag contributions in Ge \cite{herring1958phonon}, NbSb$_2$ \cite{li2022}, and Li$_{0.9}$Mo$_{6}$O$_{17}$ \cite{wang2026observation}, whereas single-band and ambipolar contributions have been resolved in Mg$_2$Pb \cite{chen2021} and TaSb$_{2}$ \cite{wu2025dirac}. However, these studies have not separately quantified the single-band diffusive, ambipolar diffusive, and phonon-drag contributions within a common framework. This issue is particularly relevant to the high-purity semimetals investigated in recent years, where large Nernst responses have been associated with highly mobile electrons and holes and substantial phonon drag \cite{li2022,hu2025,xu2021,wu2025dirac}. In such systems, all three contributions may coexist in the measured Nernst response. Disentangling their respective contributions is therefore essential for elucidating the microscopic origin of the large Nernst effect. Furthermore, the validity of the scaling relation for the single-band diffusive Nernst thermopower given by Eq. \eqref{eq:intro_Syx_intrinsic} in semimetallic systems, where ambipolar effects are expected to be significant, has yet to be established.

Here, we investigate the Nernst effect in the topologically trivial semimetal WSi$_{2}$, which exhibits an extremely large magnetoresistance owing to nearly perfect carrier compensation and high carrier mobility \cite{mondal2020extremely,pavlosiuk2022giant,koster2024giant}. The Nernst thermopower reaches $695~\mathrm{\mu V/K}$ at 25 K and 6 T, comparable to those reported for topological semimetals. By disentangling the diffusive contributions arising from the single-band and ambipolar effects, as well as the phonon-drag contribution, using the magnetotransport results, we find that the large Nernst response is predominantly governed by the phonon-drag contribution and high carrier mobility. We further establish a universal scaling relation that incorporates both the single-band and ambipolar contributions from thermal diffusion, and find that the Nernst thermopower in multicarrier systems can be enhanced by ambipolar conduction. These results provide a framework for understanding and enhancing the Nernst response in multicarrier systems.

\section{Method}
\subsection{Crystal growth}
Polycrystalline sample was first synthesized. Starting materials with the ratio of $\mathrm{W:Si}=1:2.1$ (5$\%$ excess) were melted in a tetra-arc furnace under Ar atmosphere. Then, the WSi$_2$ single crystal was grown using the Czochralski method in a tetra-arc furnace under Ar atmosphere \cite{mondal2020extremely, ohsumi2024}.
The sample dimension is typical Hall bar shape with sample size of 2.0$\times$1.0$\times$0.1 mm$^3$. The detail of growth method and results of sample characterization were reported in our previous study \cite{ohsumi2024}.

\subsection{Transport measurement}
Figure \ref{fig1.concept}(b) shows the schematics of the experimental setup. Also, the upper inset shows the photograph of the actual experimental setup. Magnetoresistivity, Hall resistivity, and Nernst thermopower were measured using a home-made probe from 10 to 80 K.
The electrical resistivity $\rho_{xx}$ and Hall resistivity $\rho_{yx}$ were measured using a four-probe method with different Keithley 2182A nanovoltmeters. The electrical current of $I=3~\mathrm{mA}$ was provided along the $a$-axis by a Keithley 6221 dc current source. The magnetic fields were applied along the $c$-axis and were controlled from -6 T to 6 T by using AX Cryogen free Mag (Axis). To measure low-field resistivity finely, we conducted the additional measurements, and the data were combined to construct the full magnetic-field dependence. The Nernst thermopower $S_{yx}$ was measured using a steady-state method. The temperature gradient were applied along the $a$-axis by using a chip resistor via copper foil and the temperature difference $\Delta T_{x}$ were measured with chromel-constantan differential thermocouples. The copper foil and the thermocouples were affixed to the sample using silver epoxy (Dupont 4922N).

The magnetoresistivity $\rho_{xx}\left(B\right)$ were extracted by symmetrizing with respect to magnetic field, while the Nernst thermopower $S_{yx}\left(B\right)$ and Hall resistivity $\rho_{yx}\left(B\right)$ were obtained by anti-symmetrization, given as
\begin{align}
\rho_{xx}\left(B\right)&=\dfrac{1}{2}\left[\rho_{xx}\left(+B\right)+\rho_{xx}\left(-B\right)\right]\text{,}\label{eq:method_rho_xx}\\
\rho_{yx}\left(B\right)&=\dfrac{1}{2}\left[\rho_{yx}\left(+B\right)-\rho_{yx}\left(-B\right)\right]\text{, and}\label{eq:method_rho_yx}\\
S_{yx}\left(B\right)&=\dfrac{1}{2}\dfrac{l}{w}\left[\dfrac{\Delta V_{y}\left(+B\right)}{\Delta T_{x}\left(+B\right)}-\dfrac{\Delta V_{y}\left(-B\right)}{\Delta T_{x}\left(-B\right)}\right],\label{eq:method_S_yx}
\end{align}
where $\Delta V_{y}$ is the thermoelectric voltages along the $y$ direction; and $l$ and $w$ are the distances between the thermocouple contacts and the width of the sample, respectively. We simultaneously measured the transverse temperature difference $\Delta T_y$. As shown in Fig. S1 of the Supplementary Materials, $\Delta T_y$ is sufficiently small compared with $\Delta T_x$, indicating that the Seebeck voltage along the $y$ direction induced by $\Delta T_y$ is negligible \cite{kuga2026semiclassical}.

\subsection{First-principles calculations}
We performed first-principles calculations based on density functional theory using QUANTUM ESPRESSO \cite{giannozzi2009quantum,giannozzi2017advanced}. We used the Perdew-Burke-Ernzerhof generalized-gradient-approximation (PBE-GGA) exchange-correlation functional. The cutoff energies for plane waves and charge densities were set to 90 and 720 Ry, respectively, and the dense $k$-point mesh was set to a uniform grid of $30\times30\times30$ to ensure the convergence. 
We used the on-site Coulomb energy $U=2.5$~eV for W ion \cite{Solovyev1994} and performed fully relativistic calculations with spin-orbit coupling (DFT+$U$+SOC). The present calculations are not spin-polarized.

\section{Results and discussion}
\subsection{Two-band analysis of the Hall conductivity}
Figure \ref{fig1.concept}(e) shows the calculated electronic band structure of WSi$_{2}$. The corresponding Brillouin zone is shown in Fig. \ref{fig1.concept}(d). WSi$_{2}$ is a semimetal with a hole pocket centered at the Brillouin-zone and an electron pocket at the zone boundary.
In order to determine the carrier concentration and the carrier mobility of each type of carrier, we perform a two-band analysis. The Hall conductivity $\sigma_{xy}$ is experimentally determined as
\begin{align}
    \sigma_{xy}=\dfrac{-\rho_{xy}}{\rho_{xx}\rho_{yy}-\rho_{xy}\rho_{yx}},\label{eq:sig_xy_general}
\end{align}
where $\rho_{ij}\,\left(i,j=x,y\right)$ denotes the resistivity tensor component. In our experimental configuration, the $x$ direction and $y$ direction are parallel to the $a$- and $b$-axis, respectively. Figure \ref{fig1.concept}(c) shows the crystal structure of WSi$_{2}$. The space group is $I4/mmm$ (No. 139), in which the $a$- and $b$-axis are equivalent. Accordingly, the diagonal components of the resistivity tensor $\rho_{xx}$ and $\rho_{yy}$ are also equivalent, satisfying $\rho_{xx}=\rho_{yy}$. Also, using Onsager's reciprocity, $\sigma_{xy}$ is simply obtained as
\begin{align}
    \sigma_{xy}=\dfrac{\rho_{yx}}{\rho^{2}_{xx}+\rho^{2}_{yx}}.\label{eq:sig_xy_reduced}
\end{align}
The magnetoresistivity $\rho_{xx}$ and Hall resistivity $\rho_{yx}$ data are shown in Fig. S2 (see Supplementary Materials).
Figure \ref{fig:two_band_analysis}(a) shows the magnetic field dependence of Hall conductivity $\sigma_{xy}$. At low temperature, $\sigma_{xy}$ decreases monotonically, reflecting the large carrier mobility. In the two-band systems, the Hall conductivity $\sigma_{xy}$ is expressed as
\begin{align}
    \sigma_{xy} = -\dfrac{n_{\mathrm{e}}e\mu^{2}_{\mathrm{e}}B}{1+\mu_{\mathrm{e}}^2B^2}+\dfrac{n_{\mathrm{h}}e\mu^{2}_{\mathrm{h}}B}{1+\mu_{\mathrm{h}}^2B^2},\label{eq:Hall_cond_fit}
\end{align}
where $n_{\eta}$ and $\mu_{\eta}$ $\left(\eta=\mathrm{e}, \mathrm{h}\right)$ are the carrier concentration and carrier mobility of the electron pocket and the hole pocket, respectively. We fit the Hall conductivity using Eq. \eqref{eq:Hall_cond_fit}. The uncertainty in the Hall conductivity is determined from the uncertainty in the resistivity measurements. The dominant source of uncertainty in the resistivity is the geometrical uncertainty, such as that associated with the distance between the voltage contacts. Since this geometrical uncertainty results in a multiplicative error in the resistivity, its relative uncertainty is independent of the magnetic field. Therefore, we performed the fitting on a logarithmic scale. Figure \ref{fig:two_band_analysis}(a) also shows the fit results and these capture the overall behavior. Figure \ref{fig:two_band_analysis}(b) shows the temperature dependence of the determined fitting parameters. The carrier concentrations of electrons and holes are nearly compensated and exhibit weak temperature dependence. The carrier mobilities are relatively high at low temperatures, consistent with the extremely large magnetoresistance reported for this material \cite{mondal2020extremely,pavlosiuk2022giant}, and are comparable to those of some topological semimetals \cite{huang2015,li2016Cd3As2,fu2020,huang2021}. These characteristics identify WSi$_2$ as a compensated semimetal with high carrier mobility. Both carrier mobilities are nearly constant below 20 K, and decrease monotonically with increasing temperature, which can be attributed to neutral impurity scattering and electron–phonon scattering, the dominant scattering mechanism in this material \cite{nava1989analysis}. In addition, the carrier mobilities exhibit a pronounced carrier-type dependence, with $\mu_{\mathrm{h}}>\mu_{\mathrm{e}}$ over the entire measured temperature range. This difference is consistent with positive Hall resistivity and Seebeck thermopower along the $a$-axis \cite{mondal2020extremely,Koster2023,ohsumi2024}.
\begin{figure}[!t] 
\begin{center}
\includegraphics[width=8.5cm]{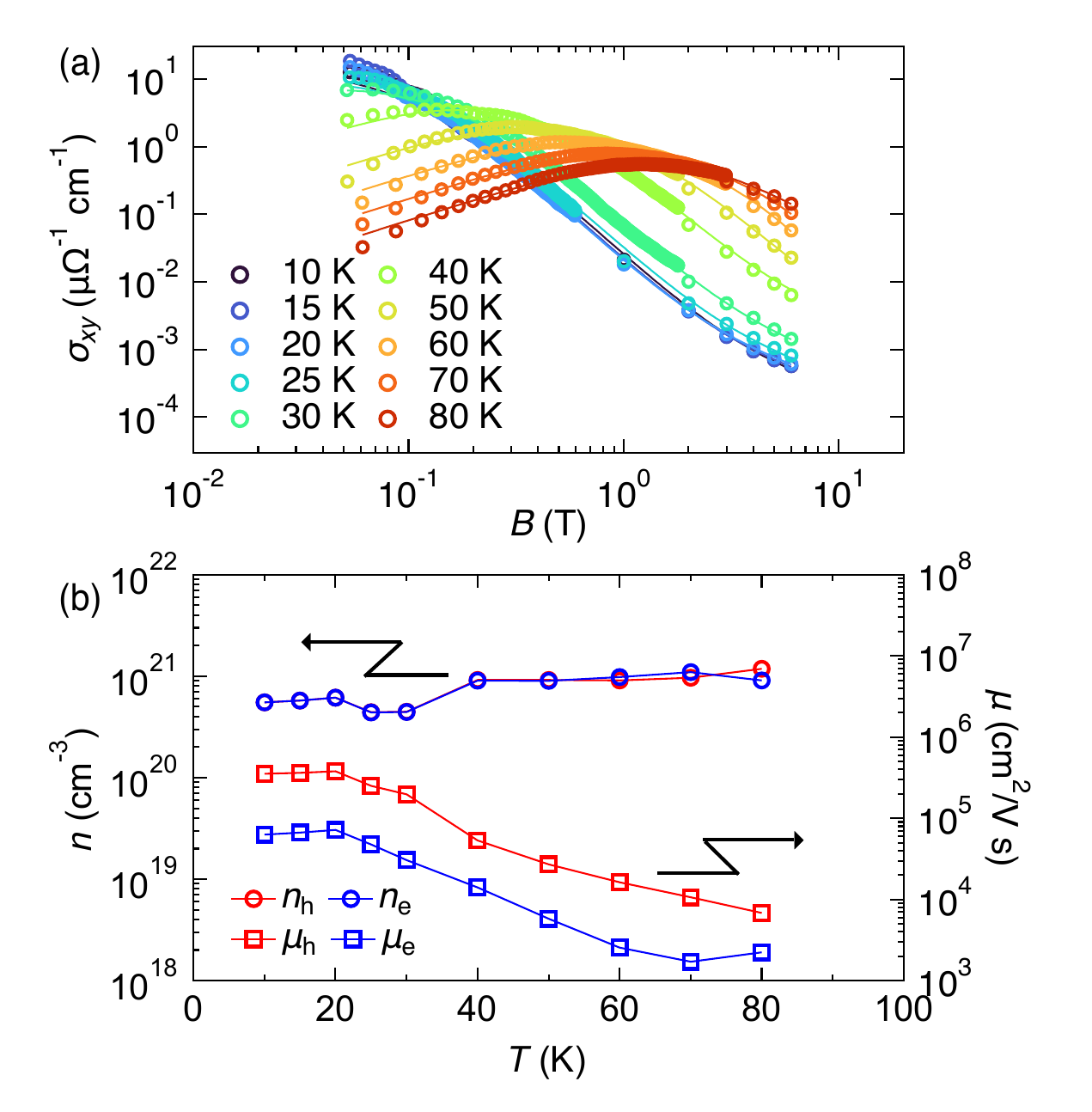}
\caption{
(a) Magnetic-field dependence of the Hall conductivity $\sigma_{xy}$. The fit results based on Eq. \eqref{eq:Hall_cond_fit} are also shown.
(b) Temperature dependence of the carrier concentration $n_{\eta}$ and  the carrier mobility $\mu_{\eta}$. $\eta=\mathrm{e\,\left(h\right)}$ denotes the electron (hole) component.
}
\label{fig:two_band_analysis}
\end{center}
\end{figure}

\subsection{Nernst effect}
\begin{figure}[!t]
\begin{center}
\includegraphics[width=8cm]{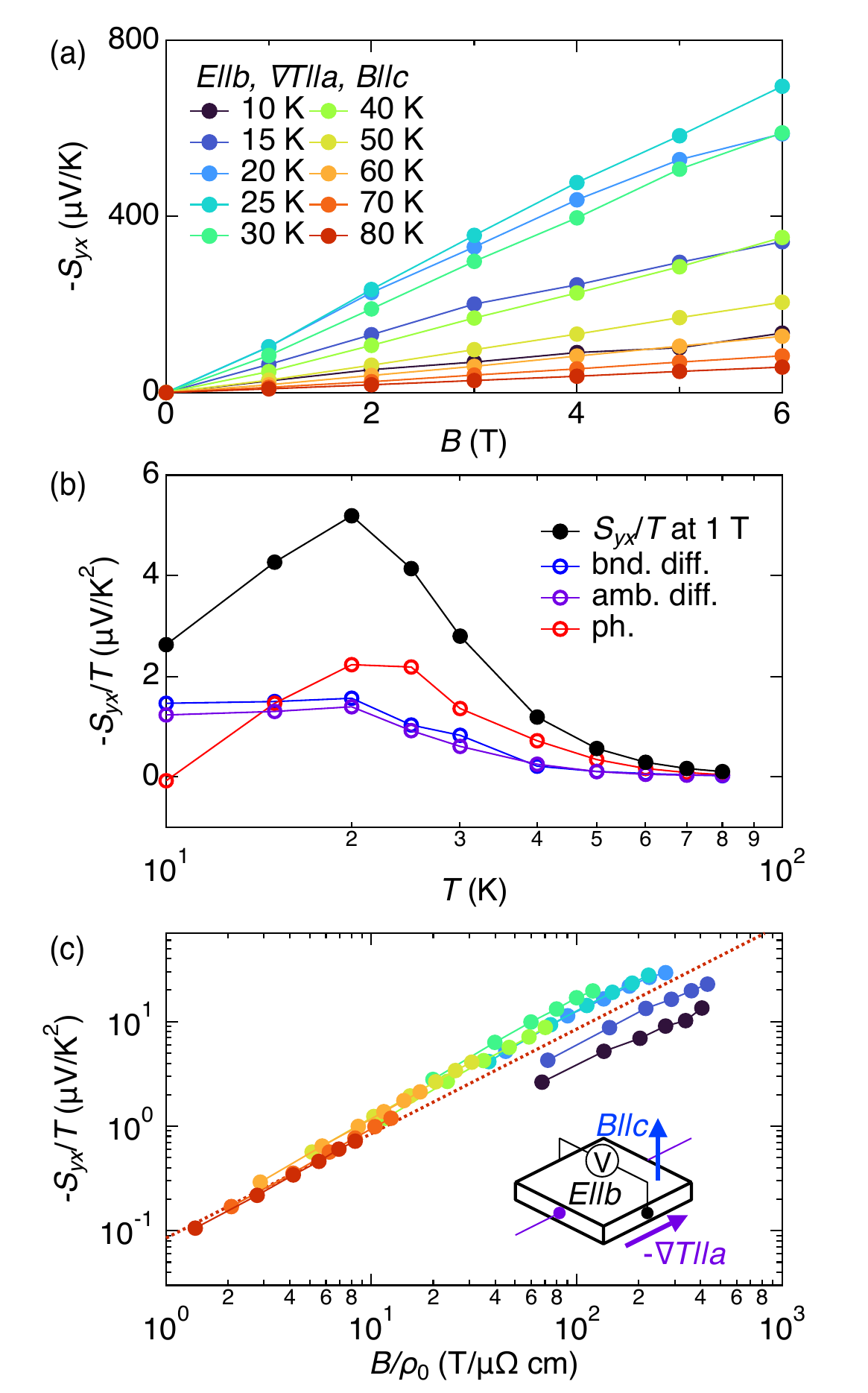}
\caption{
(a) Magnetic-field dependence of the Nernst thermopower $S_{yx}$ at various temperatures. The temperature gradient $\bm{\nabla}T$ and the magnetic field $\bm{B}$ are applied along the $a$- and $c$-axes, respectively, and the Nernst voltage is measured along the $b$-axis.
(b) Temperature dependence of the estimated Nernst thermopower. The labels single-band diffusive (bnd. diff.), ambipolar diffusive (amb. diff.), and phonon-drag (ph.) denote $S^{\mathrm{bnd.\,diff.}}_{yx}$, $S^{\mathrm{amb.\,diff.}}_{yx}$, and $S^{\mathrm{ph.}}_{yx}$, respectively. The total Nernst thermopower at 1 T is also shown.
(c) Relationship between $S_{yx}/T$ and $B/\rho_{0}$, where $\rho_{0}$ is the zero-field resistivity along the $a$-axis. The dotted line represents a linear fit to $S_{yx}/T$ as a function of $B/\rho_{0}$ at 80 K.
}
\label{fig:Nernst}
\end{center}
\end{figure}

Figure \ref{fig:Nernst}(a) shows the magnetic-field dependence of the Nernst thermopower $S_{yx}$. $S_{yx}$ increases approximately linearly with increasing magnetic field and reaches a maximum value of 695 $\mathrm{\mu V/K}$ at 25 K and 6 T, which is comparable to those reported for other semimetallic compounds \cite{fu2018large,watzman2018dirac,chen2021,li2022,wu2024large,behnami2025large}. Together with the axis-dependent conduction polarity (ADCP) of the Seebeck thermopower, these results demonstrate the potential of WSi$_{2}$ for TTE conversion both without a magnetic field, through the ADCP of Seebeck effect, and under a finite magnetic field, through the Nernst effect. The coexistence of the ADCP and large Nernst thermopower has been reported in MoSi$_{2}$ and KMgBi \cite{manako2025axis,pavlosiuk2026coexistence,ochs2024}.

In order to clarify the origin of the observed large Nernst thermopower, we estimate the Nernst thermopower into single-band diffusive, ambipolar diffusive, and phonon-drag contributions. The total Nernst thermopower $S_{yx}$ in multicarrier compounds is expressed as the sum of these contributions:

\begin{align}
    S_{yx} = S^{\mathrm{bnd.\,diff.}}_{yx}+S^{\mathrm{amb.\,diff.}}_{yx}+S^{\mathrm{ph.}}_{yx},\label{eq:S_yx_tot}
\end{align}
where $S^{\mathrm{bnd.\,diff.}}_{yx}$, $S^{\mathrm{amb.\,diff.}}_{yx}$, and $S^{\mathrm{ph.}}_{yx}$ denote the single-band diffusive, ambipolar diffusive, and phonon-drag contributions to the Nernst thermopower, respectively. These diffusive contributions can be expressed in terms of the band-resolved transport coefficients, retaining only terms up to first order in the magnetic field, as follows:

\begin{align}                      
    S^{\mathrm{bnd.\,diff.}}_{yx}&=\dfrac{\sigma_{\mathrm{e}}S^{\mathrm{diff.}}_{yx,\mathrm{e}}+\sigma_{\mathrm{h}}S^{\mathrm{diff.}}_{yx,\mathrm{h}}}{\sigma_{\mathrm{e}}+\sigma_{\mathrm{h}}}\mathrm{,}\label{eq:S_yx_int}\\
    S^{\mathrm{amb.\,diff.}}_{yx}&=-\dfrac{\sigma_{\mathrm{e}}\sigma_{\mathrm{h}}\left(\mu_{\mathrm{e}}+\mu_{\mathrm{h}}\right)B\left(S^{\mathrm{diff.}}_{xx,\mathrm{h}}-S^{\mathrm{diff.}}_{xx,\mathrm{e}}\right)}{\left(\sigma_{\mathrm{e}}+\sigma_{\mathrm{h}}\right)^2}\label{eq:S_yx_diff}
\end{align}
where $\sigma_{\mathrm{\eta}}\equiv n_{\eta}e\mu_{\eta}\,\left(\mathrm{\eta}=\mathrm{e,\,h}\right)$ denotes the band-resolved electrical conductivity of the $\mathrm{\eta}$ pocket, and $S^{\mathrm{diff.}}_{yx,\mathrm{\eta}}$ and $S^{\mathrm{diff.}}_{xx,\mathrm{\eta}}$ denote the diffusive Nernst thermopower and diffusive Seebeck thermopower of the $\eta$ pocket, respectively. The diffusive Nernst thermopower and the diffusive Seebeck thermopower are related to the Mott relation as

\begin{align}
    S^{\mathrm{diff.}}_{yx,\eta}/B&=\mp\dfrac{\pi^2}{3}\dfrac{k_{\mathrm{B}}}{e}k_{\mathrm{B}}T\left.\dfrac{\partial\mu_{\eta}}{\partial\varepsilon}\right|_{\varepsilon=E_{\mathrm{F},\eta}}\mathrm{,}\label{eq:S_yx_eta}\\
    S^{\mathrm{diff.}}_{xx,\eta}&=-\dfrac{\pi^2}{3}\dfrac{k_{\mathrm{B}}}{e}k_{\mathrm{B}}T\left.\dfrac{\partial}{\partial\varepsilon}\ln \left(n_{\eta}e\mu_{\eta}\right)\right|_{\varepsilon=E_{\mathrm{F},\eta}},\label{eq:S_xx_diff_eta}
\end{align}
where $E_{\mathrm{F},\eta}$ denotes the Fermi level of the $\eta$ pocket \cite{blatt2012thermoelectric,behnia2007}. The upper and the lower signs are for electron and hole pocket, respectively. Here, we assume spherical Fermi surfaces and approximate the energy derivative of the carrier mobility as $\partial\mu_{\eta}/\partial\varepsilon\simeq\mu_{\eta}/\varepsilon$ \cite{bel2004thermoelectricity}. Under these assumptions, the band-resolved transport coefficients are obtained as

\begin{align}
    S^{\mathrm{diff.}}_{yx,\eta}/B&=-\dfrac{\pi^2}{3}\dfrac{k_{\mathrm{B}}}{e}\mu_{\eta}\dfrac{k_{\mathrm{B}}T}{\left|E_{\mathrm{F},\eta}\right|},\label{eq:S_yx_eta_reduced}\\
    S^{\mathrm{diff.}}_{xx,\eta}&=\mp\dfrac{5\pi^2}{6}\dfrac{k_{\mathrm{B}}}{e}\dfrac{k_{\mathrm{B}}T}{\left|E_{\mathrm{F},\eta}\right|}\mathrm.\label{eq:S_xx_diff_eta_reduced}
\end{align}
We note that $E_{\mathrm{F,e}}>0$ and $E_{\mathrm{F,h}}<0$, resulting in $\mu_{\mathrm{e}}/E_{\mathrm{F,e}}>0$ and $\mu_{\mathrm{h}}/E_{\mathrm{F,h}}<0$. Using the calculated Fermi levels and the carrier mobilities obtained from the two-band analysis, we estimate $S^{\mathrm{diff.}}_{yx,\eta}$ and $S^{\mathrm{diff.}}_{xx,\eta}$. We then use these quantities, together with the carrier concentrations and mobilities, to evaluate $S^{\mathrm{bnd.\,diff.}}_{yx}$ and $S^{\mathrm{amb.\,diff.}}_{yx}$ from Eqs. \eqref{eq:S_yx_int} and \eqref{eq:S_yx_diff}, respectively. Finally, we obtain the phonon-drag contribution $S^{\mathrm{ph.}}_{yx}$ by subtracting $S^{\mathrm{bnd.\,diff.}}_{yx}$ and $S^{\mathrm{amb.\,diff.}}_{yx}$ from the experimentally measured Nernst thermopower.

Figure \ref{fig:Nernst}(b) summarizes the temperature dependence of the Nernst thermopower components at 1 T. The positive phonon-drag component at 10 K is likely attributed to an overestimation of the diffusion contributions arising from the simple assumption of the exponent for the energy dependence of the carrier mobility. Above 15 K, the phonon-drag component $S^{\mathrm{ph.}}_{yx}$ provides the dominant contribution to the Nernst thermopower. Accordingly, the large Nernst thermopower observed at 25 K can be attributed primarily to the phonon-drag contribution.
Similar to the diffusive contributions, the phonon-drag contribution can be distinguished into single-band and ambipolar contributions, $S^{\mathrm{bnd.\,ph.}}_{yx}$ and $S^{\mathrm{amb.\,ph.}}_{yx}$, respectively, and expressed as

\begin{align}
    S^{\mathrm{ph.}}_{yx}&=S^{\mathrm{bnd.\,ph.}}_{yx}+S^{\mathrm{amb.\,ph.}}_{yx},\label{eq:S_yx_ph}\\
    S^{\mathrm{bnd.\,ph.}}_{yx}&=\dfrac{\sigma_{\mathrm{e}}S^{\mathrm{ph.}}_{yx,\mathrm{e}}+\sigma_{\mathrm{h}}S^{\mathrm{ph.}}_{yx,\mathrm{h}}}{\sigma_{\mathrm{e}}+\sigma_{\mathrm{h}}}\mathrm{,\,and}\label{eq:S_yx_ph_int}\\
    S^{\mathrm{amb.\,ph.}}_{yx}&=-\dfrac{\sigma_{\mathrm{e}}\sigma_{\mathrm{h}}\left(\mu_{\mathrm{e}}+\mu_{\mathrm{h}}\right)B\left(S^{\mathrm{ph.}}_{xx,\mathrm{h}}-S^{\mathrm{ph.}}_{xx,\mathrm{e}}\right)}{\left(\sigma_{\mathrm{e}}+\sigma_{\mathrm{h}}\right)^2},\label{eq:S_yx_ph_bip}
\end{align}
where $S^{\mathrm{ph.}}_{yx,\mathrm{\eta}}$ and $S^{\mathrm{ph.}}_{xx,\mathrm{\eta}}$ denote the phonon-drag Nernst thermopower and zero-field phonon-drag Seebeck thermopower of the $\eta$ pocket, respectively \cite{zianni1994,xu2021}. Furthermore, the phonon-drag Nernst thermopower is approximately proportional to the carrier mobility and the longitudinal phonon-drag contribution as $S^{\mathrm{ph.}}_{yx,\eta}\sim \mu_{\eta} S^{\mathrm{ph.}}_{xx,\eta}$ \cite{herring1958phonon}. These indicate that the large Nernst thermopower arises from the combined effects of phonon drag and high carrier mobility.

Below 20 K, however, the phonon-drag contribution rapidly decreases, and the diffusive contributions, $S^{\mathrm{bnd.\,diff.}}_{yx}$ and $S^{\mathrm{amb.\,diff.}}_{yx}$, become dominant.
The phonon-drag contribution to the Seebeck thermopower can be approximated as $S^{\mathrm{ph.}}_{xx}\sim C_{\mathrm{ph.}}/3ne$, where $C_{\mathrm{ph.}}$ is the phonon contribution to the specific heat \cite{macdonald2006thermoelectricity,matsuura2026history}. At temperatures sufficiently lower than the Debye temperature, the lattice specific heat follows $C_{\mathrm{ph.}}\propto T^3$. In addition, the carrier mobility becomes approximately temperature independent at low temperatures because impurity scattering becomes dominant. As is seen in Eq. \eqref{eq:S_yx_ph_bip}, the ambipolar phonon-drag contribution is approximately proportional to the effective carrier mobility $\mu$ and the longitudinal phonon-drag contribution, thus we obtain $S^{\mathrm{amb.\,ph.}}_{yx}/T\sim \mu S^{\mathrm{ph.}}_{xx}/T\sim T^2$. Similarly, Eq. \eqref{eq:S_yx_ph_int} indicates that the single-band phonon-drag contribution follows the same temperature dependence, $S^{\mathrm{bnd.\,ph.}}_{yx}/T\sim \mu S^{\mathrm{ph.}}_{xx}/T\sim T^2$.

In contrast, the diffusive contributions are described by the Mott formula and are proportional to temperature at temperatures sufficiently lower than the Fermi temperature. Together with the temperature-independent mobility, this gives $S^{\mathrm{bnd.\,diff.}}_{yx}/T\sim const.$ and $S^{\mathrm{amb.\,diff.}}_{yx}/T\sim \mu S^{\mathrm{amb.\,diff.}}_{xx}/T \sim const.$ at low temperature. Therefore, the phonon-drag contribution decreases more rapidly than the diffusive contributions upon cooling, resulting in a crossover of the dominant contribution around 15 K. The Debye temperature of WSi$_2$ is approximately 500 K \cite{nakamura1990}, while the Fermi temperature is estimated to be approximately 5000 K from \(E_{\mathrm{F}}\sim0.5\) eV as shown in Fig. \ref{fig1.concept}(e). Both energy scales are sufficiently higher than the crossover temperature of 15 K, supporting the use of the low-temperature approximations above. We also note that the phonon-drag contribution exceeds the diffusive contributions at 80 K. The persistence of phonon drag to relatively high temperatures has also been observed in NbSb$_2$ \cite{li2022}.

The temperature dependence of the Nernst thermopower can also be captured by its relation to the zero-field resistivity. Equations \eqref{eq:S_yx_int}-\eqref{eq:S_yx_ph_bip} indicate that the Nernst thermopower scales with the carrier mobility, regardless of the contributions. Therefore, the Nernst thermopower can be expressed as

\begin{align}
    \dfrac{S_{yx}}{T}=f\left(\mu B\right),\label{eq:S_yx_Kohler}
\end{align}

where $f$ is a function determined by the detail of $S^{\mathrm{bnd.\,diff.}}_{yx}$, $S^{\mathrm{amb.\,diff.}}_{yx}$, and $S^{\mathrm{ph.}}_{yx}$. Also, the carrier mobility is related to the zero-field resistivity $\rho_0$ through $1/\rho_{0}\propto\mu$. Thus, assuming that the carrier concentration is insensitive to temperature, Eq. \eqref{eq:S_yx_Kohler} can be rewritten as

\begin{align}
    \dfrac{S_{yx}}{T}=f\left(\dfrac{B}{\rho_{0}}\right).\label{eq:S_yx_Kohler_reduced}
\end{align}
This relationship provides a Nernst analogue of conventional Kohler's scaling for magnetoresistance \cite{Kohler1938,harris1995,xu2021extended}. Figure \ref{fig:Nernst}(c) shows the relationship between $S_{yx}/T$ and $B/\rho_{0}$ at various temperatures. 
The values of $S_{yx}/T$ above 15 K exceed the extrapolated values from the linear fit at 80 K, whereas those at 10 and 15 K fall below the extrapolation. These results imply that the relative contribution of phonon drag increases as the temperature decreases from higher temperatures, but drops rapidly at the lowest temperatures as phonon excitations become suppressed.

\subsection{Nernst coefficient enhanced by ambipolar contribution}
The universal scaling of the Nernst thermopower given by Eq. \eqref{eq:intro_Syx_intrinsic} is based on the single-band diffusive contribution. In multicarrier systems, however, the Nernst thermopower can be significantly enhanced by the ambipolar contribution, as is seen in WSi$_{2}$. Here, we take both the single-band and ambipolar diffusive contributions into account and reevaluate the magnitude of the Nernst thermopower.

\begin{figure}[!t]
\begin{center}
\includegraphics[width=8.5cm]{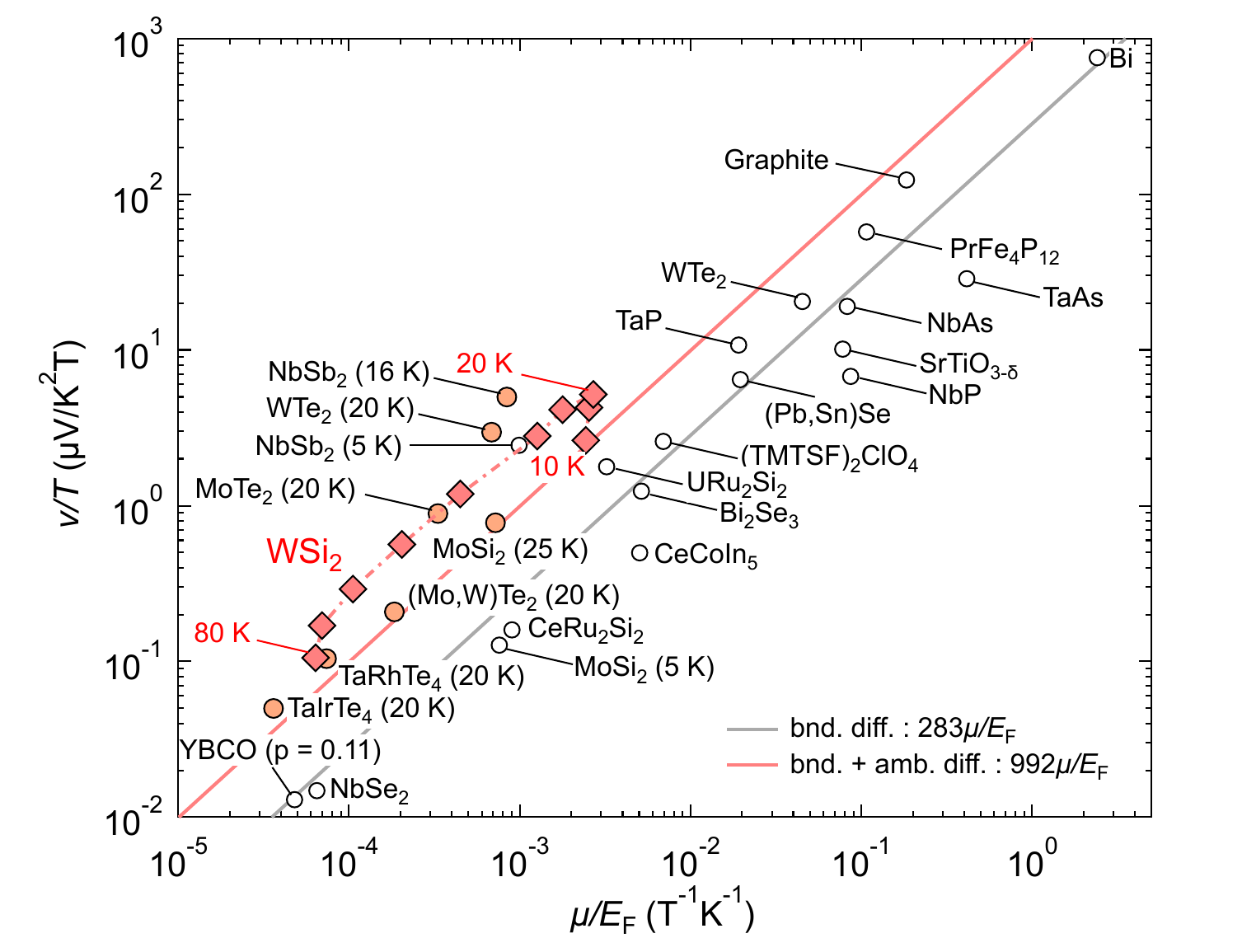}
\caption{
(a) Plot of $\nu/T$ versus $\mu/E_{\mathrm{F}}$ for various materials.  Diamond symbols represent the $\nu/T$ values of WSi$_2$ measured in the present study over the temperature range from 10 to 80 K. Data for the other materials are taken from Refs. \cite{behnia2009,behnia2016nernst,xu2021,li2022,behnami2025large,pavlosiuk2026coexistence}. Orange solid circles show the maximum values of $\nu/T$ for the respective samples, at which the phonon-drag contribution may be significant. The gray and red lines represent the universal curves considering the  single-band diffusive contribution (bnd. diff.) and both the single-band and ambipolar diffusive contributions (bnd. + amb. diff.), respectively.
}
\label{fig:scaling}
\end{center}
\end{figure}

We assume spherical and electron-hole symmetric Fermi surfaces. Accordingly, we assume perfect carrier compensation and define the effective carrier mobility and Fermi energy as $\mu=\mu_{\mathrm{e}}=\mu_{\mathrm{h}}$ and $E_{\mathrm{F}}=E_{\mathrm{F,e}}=-E_{\mathrm{F, h}}$, respectively. Substituting these parameters into Eqs. \eqref{eq:S_yx_int}, \eqref{eq:S_yx_diff}, \eqref{eq:S_yx_eta_reduced} and \eqref{eq:S_xx_diff_eta_reduced}, we obtain the Nernst thermopower including both the single-band and the ambipolar diffusive contributions as
\begin{align}
  S^{\mathrm{bnd.\,diff.}}_{yx}+S^{\mathrm{amb.\,diff.}}_{yx} =-\dfrac{7\pi^2}{6}\dfrac{k_{\mathrm{B}}}{e}\mu B\dfrac
{k_{\mathrm{B}}T}{E_{\mathrm{F}}}.\label{eq:scaling}
\end{align}
We note that the single-band diffusive contribution is identical to that given by Eq. \eqref{eq:intro_Syx_intrinsic}. The ambipolar diffusive contribution amounts to 5/2 times the single-band diffusive contribution and the resulting total Nernst thermopower, including the ambipolar diffusive contribution, is 7/2 times the single-band contribution. Figure \ref{fig:scaling} shows the relationship between the Nernst coefficient, $\nu\equiv E_{y}/B\left(-\nabla_{x}T\right)$, and the ratio of the carrier mobility to the Fermi energy $\mu/E_{\mathrm{F}}$. We determine the Nernst coefficient $\nu$ from the Nernst thermopower at 1 T, while an effective carrier mobility and Fermi energy are defined as $\mu=\sqrt{\mu_{\mathrm{e}}\mu_{\mathrm{h}}}$ and $E_{\mathrm{F}}=\left(E_{\mathrm{F,e}}+\left|E_{\mathrm{F,h}}\right|\right)/2$, respectively. The $\nu/T$ of WSi$_{2}$ roughly follows the scaling relation given by Eq. \eqref{eq:scaling}, particularly at 10 K, where the contribution from phonon drag is relatively small.
The data above 15~K deviate upward from the scaling relation due to additional phonon-drag contribution as described before, but at $T=80$~K, the contribution of phonon drag becomes relatively weaker, and $\nu/T$ approaches the scaling relation.
A similar trend is observed in NbSb$_2$, where $\nu/T$ at $T\sim16$ K is substantially enhanced relative to its low-temperature value at $T=5$ K, concomitant with an increase in the phonon-drag contribution \cite{li2022}.
 Several other multicarrier compounds, including graphite, also approximately follow the proposed scaling relation, indicating that the Nernst thermopower is enhanced by the ambipolar contribution from thermal diffusion at the lowest temperatures, with the enhancement factor governed by the ratio of the carrier mobility to the Fermi energy, $\mu/E_{\mathrm{F}}$. 

\section{Conclusions}
In conclusion, we investigated the Nernst thermopower of the compensated semimetal WSi$_{2}$ and found that it reaches $695\,\mathrm{\mu V/K}$ at 25 K and 6 T. By decomposing the Nernst thermopower into single-band diffusive, ambipolar diffusive, and phonon-drag contributions, we clarified that the large Nernst thermopower is primarily driven by the phonon-drag contribution. The scaling with the zero-field resistivity further indicates that the temperature dependence of the Nernst thermopower is governed by the carrier mobility and the relative weights of these three contributions.

Furthermore, we verified the universal scaling relation that takes both single-band and ambipolar contributions from thermal diffusion into account, demonstrating that ambipolar conduction enhances the Nernst thermopower in multicarrier systems. These results provide a framework for understanding and enhancing the Nernst effect in multicarrier systems, particularly in semimetals.

\section*{Acknowledgements}
We thank H. Manako and H. Imai for contributions during the early stage of this work. This work was partly supported by JST SPRING Grant No. JPMJSP2151, JSPS KAKENHI Grant No. 22K20360, No. 22H01166, and No. 24K06945, 
a research granted from Murata Science and Education Foundation (M25AN115), Research Foundation for the Electrotechnology of Chubu (REFEC, No. R-07203), and Kato Foundation for Promotion of Science.

\section*{Data availability}
The data that support the findings of this study are openly available at Zenodo \cite{zenodo}


%

\end{document}